\pdfoutput=1
\documentclass[conference]{IEEEtran}
\IEEEoverridecommandlockouts
\usepackage{cite}
\usepackage{amsmath,amssymb,amsfonts}
\usepackage{algorithmic}
\usepackage{graphicx}
\usepackage{textcomp}
\usepackage{xcolor}
\usepackage{booktabs}
\usepackage{multirow}
\usepackage{tabularx}
\def\BibTeX{{\rm B\kern-.05em{\sc i\kern-.025em b}\kern-.08em T\kern-.1667em\lower.7ex\hbox{E}\kern-.125emX}}

\newcommand{\dswap}{\Delta_{\mathrm{swap}}}
\newcommand{\RFaced}{\ensuremath{+13.23}}
\newcommand{\RFacedCI}{\ensuremath{[9.47,\,17.35]}}
\newcommand{\RFacedFinal}{\ensuremath{+12.57}}
\newcommand{\RFacedFinalCI}{\ensuremath{[8.96,\,16.46]}}
\newcommand{\RCommon}{\ensuremath{+13.39}}
\newcommand{\RCommonCI}{\ensuremath{[9.84,\,17.31]}}
\newcommand{\RNoNeutral}{\ensuremath{+14.36}}
\newcommand{\RNoNeutralCI}{\ensuremath{[10.38,\,19.00]}}
\newcommand{\ROrig}{\ensuremath{+12.26}}
\newcommand{\ROrigCI}{\ensuremath{[7.62,\,16.97]}}
\newcommand{\RPseudoShared}{\ensuremath{+8.44}}
\newcommand{\RPseudoSharedCI}{\ensuremath{[3.62,\,13.29]}}
\newcommand{\RPseudoBroken}{\ensuremath{+2.50}}
\newcommand{\RPseudoBrokenCI}{\ensuremath{[-2.16,\,7.09]}}
\newcommand{\RPaired}{\ensuremath{+0.97}}
\newcommand{\RPairedCI}{\ensuremath{[-3.20,\,5.24]}}
\newcommand{\RPseudoDiff}{\ensuremath{+5.93}}
\newcommand{\RPseudoDiffCI}{\ensuremath{[-0.81,\,12.54]}}
\newcommand{\RSubCI}{\ensuremath{[11.49,\,14.95]}}
\newcommand{\RVideoCI}{\ensuremath{[10.21,\,16.53]}}
\newcommand{\RStratCI}{\ensuremath{[9.99,\,16.66]}}
\newcommand{\RSeedMain}{\ensuremath{+8.21}}
\newcommand{\RSeedMainCI}{\ensuremath{[0.36,\,17.50]}}
\newcommand{\RSeedCommon}{\ensuremath{+7.14}}
\newcommand{\RSeedCommonCI}{\ensuremath{[-1.43,\,16.43]}}
\newcommand{\RSeedMerged}{\ensuremath{+7.50}}
\newcommand{\RSeedMergedCI}{\ensuremath{[2.23,\,13.04]}}
\newcommand{\RRatingLow}{\ensuremath{+12.82}}
\newcommand{\RRatingLowCI}{\ensuremath{[6.65,\,19.40]}}
\newcommand{\RRatingHigh}{\ensuremath{+15.33}}
\newcommand{\RRatingHighCI}{\ensuremath{[10.57,\,20.76]}}
\newcommand{\RRatingDiff}{\ensuremath{+2.51}}
\newcommand{\RRatingDiffCI}{\ensuremath{[-4.52,\,9.19]}}
\newcommand{\RRatingCommonDiff}{\ensuremath{+2.51}}
\newcommand{\RRatingCommonDiffCI}{\ensuremath{[-4.52,\,9.19]}}
\newcommand{\RRatingExchangeN}{\ensuremath{2554}}
\newcommand{\RRatingNeutralN}{\ensuremath{325}}
\newcommand{\RRatingTieN}{\ensuremath{30}}
\newcommand{\RRatingMissingN}{\ensuremath{0}}
\newcommand{\RRatingLowN}{\ensuremath{796}}
\newcommand{\RRatingHighN}{\ensuremath{1403}}
\newcommand{\RRatingCommonSub}{\ensuremath{109}}
\newcommand{\RRatingCommonVideo}{\ensuremath{24}}
\newcommand{\RRatingCommonRole}{\ensuremath{48}}
\newcommand{\RRatingOmittedDraws}{\ensuremath{4}}
\newcommand{\RSingleOwn}{\ensuremath{+13.31}}
\newcommand{\RSingleOwnCI}{\ensuremath{[10.52,\,16.03]}}
\newcommand{\RSingleOwnFinal}{\ensuremath{+12.36}}
\newcommand{\RSingleOwnFinalCI}{\ensuremath{[9.40,\,15.33]}}
\newcommand{\RJointMatched}{\ensuremath{+13.59}}
\newcommand{\RJointMatchedCI}{\ensuremath{[10.58,\,16.71]}}

\newcommand{\RSingleOwnDiff}{\ensuremath{-0.28}}
\newcommand{\RSingleOwnDiffCI}{\ensuremath{[-1.99,\,1.40]}}

\newcommand{\RSingleRef}{\ensuremath{+13.31}}
\newcommand{\RSingleRefCI}{\ensuremath{[10.48,\,16.10]}}

\newcommand{\RDoseFaced}{\ensuremath{+1.11}}
\newcommand{\RDoseSeed}{\ensuremath{+4.00}}

\newcommand{\RTimeGap}{\ensuremath{12.52}}
\newcommand{\RGraph}{\ensuremath{+14.64}}
\newcommand{\RGraphCI}{\ensuremath{[10.46,\,19.21]}}
\newcommand{\RGraphExposed}{\ensuremath{27.15}}

\newcommand{\RGraphUnexposed}{\ensuremath{12.52}}

\newcommand{\RGraphFinal}{\ensuremath{+11.74}}
\newcommand{\RGraphFinalCI}{\ensuremath{[8.62,\,15.24]}}
\newcommand{\RGraphFinalExposed}{\ensuremath{24.19}}

\newcommand{\RGraphFinalUnexposed}{\ensuremath{12.44}}

\newcommand{\RFacedExposed}{\ensuremath{26.80}}

\newcommand{\RFacedUnexposed}{\ensuremath{13.57}}

\newcommand{\RFacedFinalExposed}{\ensuremath{25.36}}

\newcommand{\RFacedFinalUnexposed}{\ensuremath{12.79}}

\newcommand{\RMlpCtrlCom}{\ensuremath{-0.60}}
\newcommand{\RMlpCtrlUn}{\ensuremath{-4.17}}
\newcommand{\RMlpFinalCtrlCom}{\ensuremath{-0.69}}
\newcommand{\RMlpFinalCtrlUn}{\ensuremath{-2.50}}
\newcommand{\RGraphCtrlCom}{\ensuremath{-0.37}}
\newcommand{\RGraphCtrlUn}{\ensuremath{-7.50}}
\newcommand{\RGraphFinalCtrlCom}{\ensuremath{-0.51}}
\newcommand{\RGraphFinalCtrlUn}{\ensuremath{-5.83}}
\newcommand{\REegnet}{\ensuremath{+11.12}}
\newcommand{\REegnetCI}{\ensuremath{[5.84,\,17.31]}}
\newcommand{\REegnetExposed}{\ensuremath{23.48}}
\newcommand{\REegnetUnexposed}{\ensuremath{12.36}}
\newcommand{\REegnetSteps}{2400--6000}
\newcommand{\REegnetCtrlCom}{\ensuremath{+0.46}}
\newcommand{\REegnetCtrlUn}{\ensuremath{-2.08}}
\newcommand{\REegnetFinal}{\ensuremath{+11.09}}
\newcommand{\REegnetFinalCI}{\ensuremath{[5.92,\,16.66]}}
\newcommand{\REegnetFinalExposed}{\ensuremath{23.41}}
\newcommand{\REegnetFinalUnexposed}{\ensuremath{12.31}}
\newcommand{\REegnetFinalCtrlCom}{\ensuremath{+1.57}}
\newcommand{\REegnetFinalCtrlUn}{\ensuremath{+0.00}}
\newcommand{\RTscep}{\ensuremath{+12.83}}
\newcommand{\RTscepCI}{\ensuremath{[7.41,\,18.78]}}
\newcommand{\RTscepExposed}{\ensuremath{25.23}}
\newcommand{\RTscepUnexposed}{\ensuremath{12.41}}
\newcommand{\RTscepSteps}{1500--6000}
\newcommand{\RTscepCtrlCom}{\ensuremath{+0.28}}
\newcommand{\RTscepCtrlUn}{\ensuremath{+0.83}}
\newcommand{\RTscepFinal}{\ensuremath{+12.49}}
\newcommand{\RTscepFinalCI}{\ensuremath{[7.74,\,18.09]}}
\newcommand{\RTscepFinalExposed}{\ensuremath{25.63}}
\newcommand{\RTscepFinalUnexposed}{\ensuremath{13.14}}
\newcommand{\RTscepFinalCtrlCom}{\ensuremath{+0.19}}
\newcommand{\RTscepFinalCtrlUn}{\ensuremath{+2.92}}
\newcommand{\RConf}{\ensuremath{+10.45}}
\newcommand{\RConfCI}{\ensuremath{[4.96,\,16.44]}}
\newcommand{\RConfExposed}{\ensuremath{22.13}}
\newcommand{\RConfUnexposed}{\ensuremath{11.68}}
\newcommand{\RConfSteps}{2700--5700}
\newcommand{\RConfCtrlCom}{\ensuremath{-0.42}}
\newcommand{\RConfCtrlUn}{\ensuremath{-3.33}}
\newcommand{\RConfFinal}{\ensuremath{+10.49}}
\newcommand{\RConfFinalCI}{\ensuremath{[5.91,\,15.28]}}
\newcommand{\RConfFinalExposed}{\ensuremath{22.75}}
\newcommand{\RConfFinalUnexposed}{\ensuremath{12.26}}
\newcommand{\RConfFinalCtrlCom}{\ensuremath{+0.28}}
\newcommand{\RConfFinalCtrlUn}{\ensuremath{+3.33}}
\newcommand{\RClisa}{\ensuremath{+26.62}}
\newcommand{\RClisaCI}{\ensuremath{[19.26,\,34.41]}}
\newcommand{\RClisaExposed}{\ensuremath{38.27}}
\newcommand{\RClisaUnexposed}{\ensuremath{11.64}}
\newcommand{\RClisaSteps}{2100--3000}
\newcommand{\RClisaCtrlCom}{\ensuremath{-3.29}}
\newcommand{\RClisaCtrlUn}{\ensuremath{-13.33}}
\newcommand{\RClisaFinal}{\ensuremath{+27.03}}
\newcommand{\RClisaFinalCI}{\ensuremath{[20.23,\,34.18]}}
\newcommand{\RClisaFinalExposed}{\ensuremath{38.47}}
\newcommand{\RClisaFinalUnexposed}{\ensuremath{11.44}}
\newcommand{\RClisaFinalCtrlCom}{\ensuremath{-2.08}}
\newcommand{\RClisaFinalCtrlUn}{\ensuremath{-4.17}}
\newcommand{\RSeedIVDgcnnWinSel}{\ensuremath{+4.17}}
\newcommand{\RSeedIVDgcnnWinSelCI}{\ensuremath{[0.00,\,8.61]}}

\newcommand{\RSeedIVDgcnnWinSelNll}{\ensuremath{-0.142}}
\newcommand{\RSeedIVDgcnnWinSelNllCI}{\ensuremath{[-0.282,\,-0.005]}}

\newcommand{\RSeedIVDgcnnWinFinal}{\ensuremath{+4.44}}
\newcommand{\RSeedIVDgcnnWinFinalCI}{\ensuremath{[0.46,\,9.35]}}

\newcommand{\RSeedIVDgcnnWinFinalNll}{\ensuremath{-0.495}}
\newcommand{\RSeedIVDgcnnWinFinalNllCI}{\ensuremath{[-1.222,\,0.140]}}

\newcommand{\RSeedIVDgcnnWinNoNeuSel}{\ensuremath{+6.54}}
\newcommand{\RSeedIVDgcnnWinNoNeuSelCI}{\ensuremath{[2.35,\,11.23]}}

\newcommand{\RSeedIVDgcnnWinNoNeuFinal}{\ensuremath{+4.94}}
\newcommand{\RSeedIVDgcnnWinNoNeuFinalCI}{\ensuremath{[0.25,\,10.49]}}

\newcommand{\RSeedIVDgcnnWinComFinal}{\ensuremath{+5.65}}
\newcommand{\RSeedIVDgcnnWinComFinalCI}{\ensuremath{[1.76,\,9.54]}}

\newcommand{\RSeedIVDgcnnWinComFinalNll}{\ensuremath{-0.438}}
\newcommand{\RSeedIVDgcnnWinComFinalNllCI}{\ensuremath{[-1.139,\,0.156]}}

\newcommand{\RSeedIVDgcnnTrialSel}{\ensuremath{+3.06}}
\newcommand{\RSeedIVDgcnnTrialSelCI}{\ensuremath{[-0.93,\,6.85]}}

\newcommand{\RSeedIVDgcnnTrialSelNll}{\ensuremath{-0.211}}
\newcommand{\RSeedIVDgcnnTrialSelNllCI}{\ensuremath{[-0.399,\,-0.055]}}
\newcommand{\RSeedIVDgcnnTrialFinal}{\ensuremath{+3.61}}
\newcommand{\RSeedIVDgcnnTrialFinalCI}{\ensuremath{[-0.46,\,7.87]}}

\newcommand{\RSeedIVDgcnnTrialFinalNll}{\ensuremath{-0.525}}
\newcommand{\RSeedIVDgcnnTrialFinalNllCI}{\ensuremath{[-1.137,\,0.061]}}
\newcommand{\RSeedIVDgcnnTrialNoNeuSel}{\ensuremath{+3.95}}
\newcommand{\RSeedIVDgcnnTrialNoNeuSelCI}{\ensuremath{[-0.37,\,8.02]}}

\newcommand{\RSeedIVMlpWinSel}{\ensuremath{-0.28}}
\newcommand{\RSeedIVMlpWinSelCI}{\ensuremath{[-3.89,\,3.15]}}

\newcommand{\RSeedIVMlpWinSelNll}{\ensuremath{-0.133}}
\newcommand{\RSeedIVMlpWinSelNllCI}{\ensuremath{[-0.388,\,0.096]}}

\newcommand{\RSeedIVMlpWinFinal}{\ensuremath{+1.94}}
\newcommand{\RSeedIVMlpWinFinalCI}{\ensuremath{[-2.31,\,6.39]}}

\newcommand{\RSeedIVMlpWinFinalNll}{\ensuremath{-0.300}}
\newcommand{\RSeedIVMlpWinFinalNllCI}{\ensuremath{[-0.736,\,0.117]}}

\newcommand{\RSeedIVMlpWinNoNeuFinal}{\ensuremath{+3.46}}
\newcommand{\RSeedIVMlpWinNoNeuFinalCI}{\ensuremath{[-0.99,\,8.15]}}

\newcommand{\RSeedIVMlpTrialFinal}{\ensuremath{+1.67}}
\newcommand{\RSeedIVMlpTrialFinalCI}{\ensuremath{[-2.59,\,5.74]}}

\newcommand{\RSeedIVMlpTrialFinalNll}{\ensuremath{-0.433}}
\newcommand{\RSeedIVMlpTrialFinalNllCI}{\ensuremath{[-0.945,\,0.049]}}
\newcommand{\RSeedIVMlpTrialNoNeuFinal}{\ensuremath{+1.85}}
\newcommand{\RSeedIVMlpTrialNoNeuFinalCI}{\ensuremath{[-3.33,\,6.79]}}

\begin{document}

\title{Beyond Subject Independence: Counterbalanced Evaluation Reveals Stimulus Dependence in EEG Emotion Recognition}

\author{\IEEEauthorblockN{Hao Chen}
\IEEEauthorblockA{South China Normal University\\
Guangzhou, China\\
2024024489@m.scnu.edu.cn}
\and
\IEEEauthorblockN{Jingcong Li}
\IEEEauthorblockA{South China Normal University\\
Guangzhou, China\\
lijingcong@hotmail.com}}

\maketitle

\begin{abstract}
Cross-subject electroencephalography (EEG) emotion recognition evaluates transfer to new subjects but often reuses the training stimuli, leaving stimulus dependence unexamined. Direct seen--unseen comparisons conflate training exposure with stimulus difficulty. We introduce \emph{counterbalanced stimulus exposure evaluation} (CSEE), in which two matched models train on stimulus sets differing by a within-class swap and score identical held-out EEG trials, isolating the \emph{exposure advantage} (exposed minus unexposed accuracy). On FACED, this advantage persists across diverse supervised encoders spanning spectral differential entropy (DE) features and raw waveforms (\RConf{} to \RGraph{} percentage points, pp) and more than doubles under inter-subject contrastive alignment (\RClisa{}~pp, with unexposed accuracy near chance), illustrating that aligning subjects over shared stimuli can amplify stimulus dependence. Cross-dataset evaluations on SEED-VII and SEED-IV, together with controlled label diagnostics, further show that exposure dependence varies with stimulus structure and inductive bias and is not confined to self-report concordant trials. Generalization to new subjects and new stimuli should therefore be evaluated separately.
\end{abstract}


\section{Introduction}
\IEEEPARstart{C}{ross-subject} (often termed subject-independent) EEG emotion recognition typically holds out subjects while reusing the training stimuli. This tests transfer to new people, not to new stimuli: high accuracy on familiar stimuli need not imply affective representations that generalize to unfamiliar media.

\begin{figure*}[t]
\centering
\includegraphics[width=0.92\textwidth]{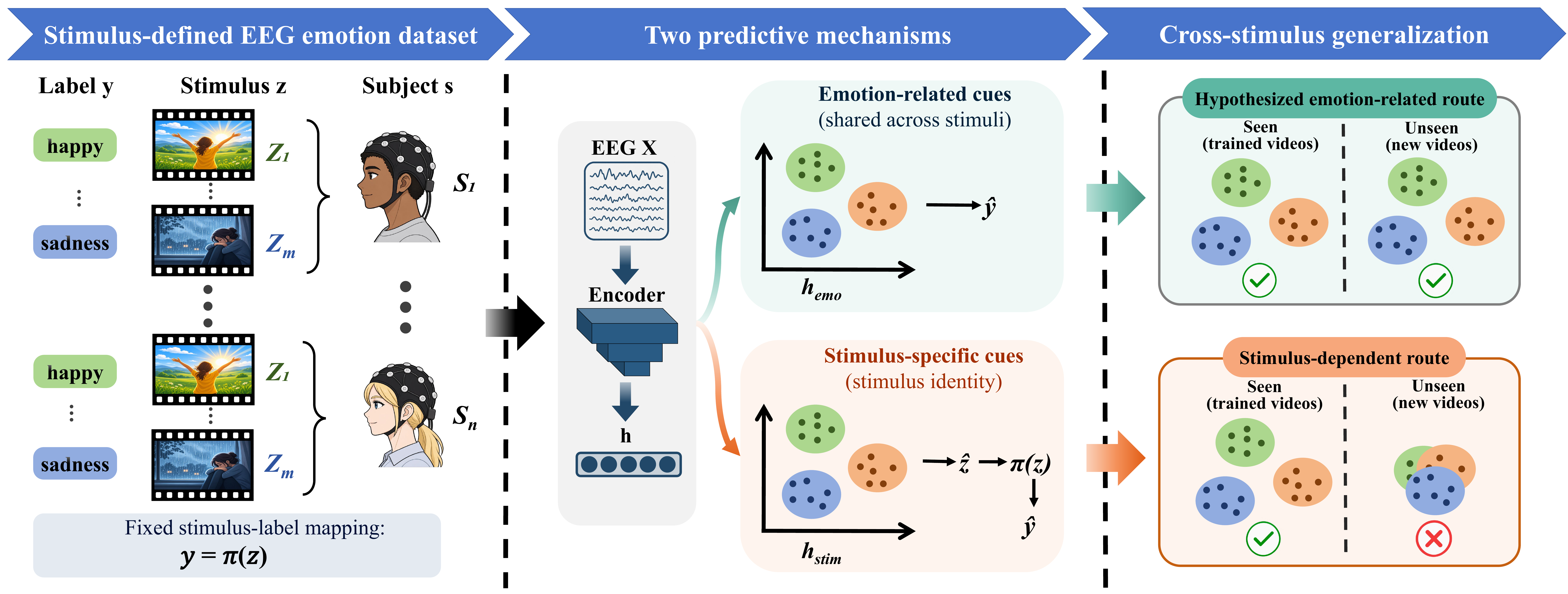}
\caption{Schematic of two possible prediction routes. Left: Each video $z$ has the same assigned label $y=\pi(z)$ across subjects. Middle: Shared emotion cues ($h_{\mathrm{emo}}$, top) predict labels directly; stimulus-specific cues ($h_{\mathrm{stim}}$, bottom) predict labels via inferred video identity $\hat z$. Right: Check marks and the cross indicate schematic success and failure on seen or unseen videos.}
\label{fig:mechanism}
\end{figure*}

In \emph{stimulus-defined} EEG datasets such as FACED, participants (hereafter subjects) watch a shared set of videos with pre-assigned emotion labels: every trial elicited by video $z$ receives label $y=\pi(z)$ regardless of individual ratings. High accuracy on familiar videos has two possible explanations (Fig.~\ref{fig:mechanism}): the model may infer video identity from stimulus-specific EEG cues and map it to $\pi(z)$, or exposure may aid recognition of a genuine video-specific affective response. Subject holdout alone cannot separate these routes.

A natural next step is holding out stimuli from training and comparing a single model on \emph{seen} vs.\ \emph{unseen} stimuli for held-out subjects. However, this compares \emph{two different test sets}: if seen stimuli are easier, a gap appears without any exposure benefit. Joint subject--stimulus holdout measures transfer to new stimuli \cite{bendrich2022feature}, but not how exposure changes accuracy on identical trials.

Our \emph{counterbalanced stimulus exposure evaluation} (CSEE) swaps the training EEG trials associated with class-matched stimuli between two matched models while keeping the test trials fixed. For each class, the models share a set of training stimuli and each sees a different member of an exchange pair. Both models score the same EEG trials from held-out subjects. Let $b$ and $u$ denote the sets of videos seen only by model $F_b$ and only by model $F_u$, respectively, and let $A(F,r)$ denote the accuracy of model $F$ on trials from set $r$. We average the two exposed-minus-unexposed differences:
\begin{equation}
\dswap=\tfrac12\big(A(F_b,b)-A(F_u,b)+A(F_u,u)-A(F_b,u)\big).
\label{eq:csee}
\end{equation}
Because each stimulus is compared with itself, fixed additive differences in stimulus difficulty cancel.

Our contributions are threefold:

\noindent\textbf{(1) Counterbalanced evaluation protocol.} We introduce CSEE to estimate training-exposure advantages on identical held-out EEG trials, paired with crossed-bootstrap intervals capturing subject and stimulus variability. Worked examples show that conventional seen--unseen gaps can misstate even the direction of the effect.

\noindent\textbf{(2) Cross-paradigm and cross-benchmark empirical findings.} Across spectral-feature, raw-waveform, and inter-subject contrastive models on FACED, we show that exposure dependence is neither a preprocessing artifact nor confined to a single architecture---and that aligning subjects over shared stimuli can sharply amplify it. Replications on SEED-VII and SEED-IV further demonstrate how stimulus structure and encoder inductive bias govern its magnitude.

\noindent\textbf{(3) Controlled diagnostic evidence.} Localized single-class swaps, self-report stratification, pseudo-label controls, and temporal--spectral probes show that the exposure advantage does not require simultaneous multi-class replacement, persists beyond self-report concordant trials and original emotion categories, and spans multiple time segments and frequency bands.

\section{Related Work}
\subsection{Cross-Subject EEG Emotion Recognition}
\label{sec:rel-cross}
Cross-subject EEG emotion recognition seeks transferable representations despite inter-individual variability via domain adaptation, domain generalization, contrastive learning, and spatiotemporal modeling. For example, CLISA aligns subjects over shared stimuli via contrastive learning, and MSHCL combines emotion- and stimulus-level contrastive objectives \cite{shen2023contrastive,chang2025multiscale,shen2025dynamic,chen2021msmda,apicella2024toward}. These methods reduce inter-subject discrepancy, but \emph{subject invariance and stimulus invariance are distinct objectives}: subject-independent evaluation alone leaves the contribution of stimulus-related cues unresolved.

\subsection{Stimulus Confounds and Generalization Protocols}
Prior work distinguishes subject, stimulus, and joint holdout and documents EEG decoding sensitivity to data splits \cite{bendrich2022feature,morenoalcayde2024sneaky,pandilova2026participant}. Xu and Plataniotis probe identity cues in trained encoders under joint holdout \cite{xu2026howmuch}; Gerster et al.\ examine stimulus confounds and rating agreement on FACED \cite{gerster2026stimulus}; exemplar decoding separates identity from category \cite{kilgallen2024learning}. Complementing these approaches, CSEE fixes test trials and varies training exposure to estimate the exposure advantage relative to a class-matched substitute.

\subsection{Shortcut Learning and Controlled Diagnostics}
Shortcut learning exploits task-correlated signals that need not transfer under the intended shift \cite{geirhos2020shortcut}. Randomized labels and representation probes diagnose available predictive cues rather than establish which cues an emotion classifier uses \cite{hewitt2019designing,ojala2010permutation}. Crossed subject and stimulus variation also matters for uncertainty \cite{judd2012treating,westfall2014statistical}.

\section{Counterbalanced Stimulus Exposure Evaluation}
\subsection{Design and Estimand}
\begin{figure*}[t]
\centering
\includegraphics[width=0.92\textwidth]{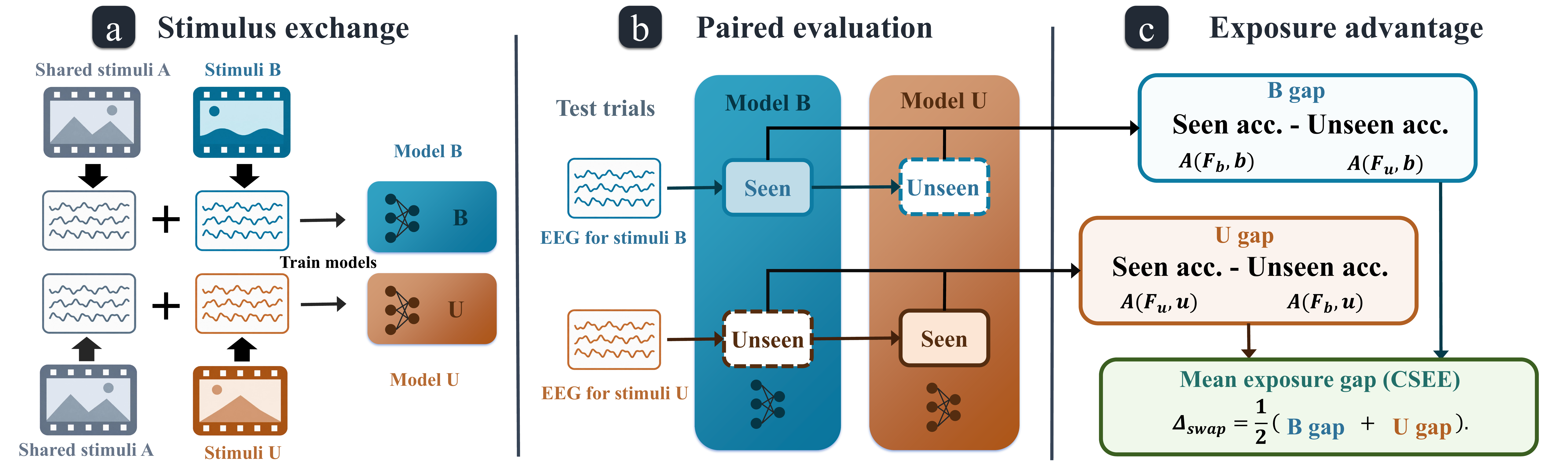}
\caption{Counterbalanced stimulus exposure evaluation (CSEE). (a) Under matched training conditions, models B and U use EEG trials from shared stimuli A and from class-matched exchange sets B and U, respectively. (b) Both models score the same held-out EEG trials. Solid and dashed boxes mark stimuli seen and unseen during training, respectively. (c) $\dswap$ averages the seen-minus-unseen accuracy differences for sets B and U.}
\label{fig:design}
\end{figure*}

For each class $c$, we specify a shared stimulus set $A_c$ and a class-matched exchange pair $(b_c,u_c)$ outside $A_c$. The arms train on $D_b=\bigcup_c(A_c\cup\{b_c\})$ and $D_u=\bigcup_c(A_c\cup\{u_c\})$. The same training procedure $\mathcal{A}$ yields $F_b=\mathcal{A}(D_b)$ and $F_u=\mathcal{A}(D_u)$, matching training subjects, stimuli per class, initialization, batch schedule, and maximum update budget (Fig.~\ref{fig:design}a). Both models score identical held-out EEG trials (Fig.~\ref{fig:design}b). We compute $d_b=A(F_b,b)-A(F_u,b)$ and $d_u=A(F_u,u)-A(F_b,u)$, then average them as $\dswap=(d_b+d_u)/2$ (Fig.~\ref{fig:design}c). The main experiments use one shared stimulus per class, $A_c=\{a_c\}$. To test whether simultaneous swaps are needed, we replace $b_j$ with $u_j$ in only one class $j$ and score the same $b_j,u_j$ trials (Sec.~\ref{sec:single-class}).

$\dswap$ estimates the exposure advantage \emph{relative to a class-matched substitute} under matched training conditions. Comparing both models on the same stimulus cancels its fixed additive difficulty term. Averaging the two exchange roles also cancels any uniform accuracy offset between models within a split. Model-by-stimulus interactions remain: a swap can change both the affective information available during training and the learned decision boundary. The contrast therefore measures the change in predictive performance due to the exchange, not a specific internal pathway.

\noindent\textbf{Worked examples.} Table~\ref{tab:worked-examples} illustrates three scenarios with fixed unexposed accuracies of 40\% on $b$ (seen only by $F_b$) and 60\% on $u$ (seen only by $F_u$). Because the conventional gap compares $F_b$ on $b$ vs.\ $u$, a $-20$~pp baseline difference creates a spurious gap under no gain, reverses the sign under equal $+10$~pp gains, and masks unequal $(+20,+5)$~pp gains, whereas CSEE recovers the exact mean gain in all three cases.

\begin{table}[t]
\caption{Worked examples with fixed unexposed accuracies. Accuracy pairs are ordered $(b,u)$. The conventional gap is $A(F_b,b)-A(F_b,u)$; CSEE averages $d_b$ and $d_u$. pp: percentage points.}
\label{tab:worked-examples}
\centering
\footnotesize\setlength{\tabcolsep}{3pt}
\begin{tabular*}{\columnwidth}{@{\extracolsep{\fill}}lccc@{}}
\toprule
Quantity & No gain & Equal gains & Unequal gains \\
\midrule
Gains $(d_b,d_u)$ (pp) & $(0,0)$ & $(+10,+10)$ & $(+20,+5)$ \\
Accuracy of $F_b$ (\%) & $(40,60)$ & $(50,60)$ & $(60,60)$ \\
Accuracy of $F_u$ (\%) & $(40,60)$ & $(40,70)$ & $(40,65)$ \\
\midrule
Conventional gap (pp) & $-20$ & $-10$ & $0$ \\
CSEE (pp) & $0$ & $+10$ & $+12.5$ \\
\bottomrule
\end{tabular*}
\end{table}

\subsection{Controls}
\noindent\textbf{Exposure-matched controls.} A training swap may affect predictions even on stimuli whose exposure status does not change. To check for spillover, we compare the two models on common stimuli (seen by both) and, where available, unused stimuli (seen by neither). Within each group, we measure the accuracy difference on the same held-out EEG trials.

\noindent\textbf{Shared normalization.} Scalers fitted separately can transform the same test EEG features differently. To test whether the exposure advantage depends on these differences, we fit one scaler on the parameter-update trials common to both arms, excluding both members of each exchange pair. We apply it to both arms' training, validation, and test features without changing their stimulus assignments.

\noindent\textbf{Implementation check.} We give both arms the same data, initialization, and training random draws and check that their fitted weights match.

\subsection{Statistical Inference}
\label{sec:inference}
\begin{figure*}[t]
\centering
\includegraphics[width=0.92\textwidth]{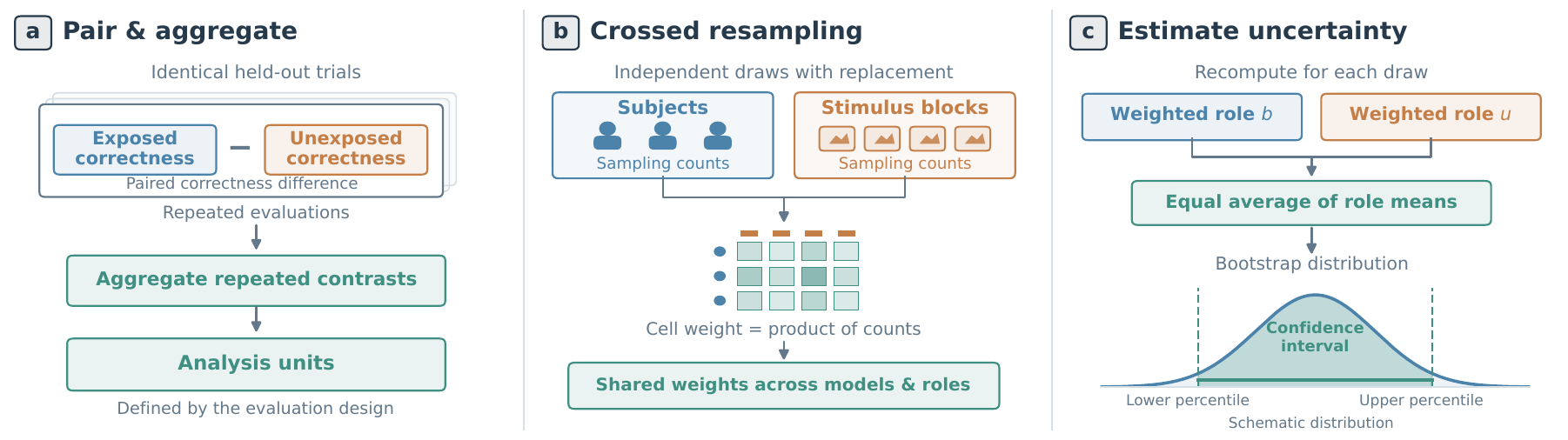}
\caption{Crossed bootstrap for CSEE. (a) Subtract unexposed from exposed correctness on the same trial and average repeats within each analysis unit. (b) Multiply subject and stimulus-block counts from independent resamples; use the same counts for both models and roles. (c) Give the two weighted role means equal weight in each draw. The dashed lines bound the 95\% percentile interval on a schematic distribution.}
\label{fig:inference}
\end{figure*}

For the main CSEE estimates, we pair both models' predictions on each held-out EEG trial, subtract the unexposed correctness indicator from the exposed one, average repeats within design-defined analysis units (Fig.~\ref{fig:inference}a), and average the two exchange-role means equally.

To account for subject and stimulus variation, we use a crossed bootstrap \cite{owen2007pigeonhole,westfall2014statistical}. Each draw resamples subjects and stimulus blocks independently with replacement at their observed sizes (Fig.~\ref{fig:inference}b), weighting each unit by the product of its subject and block counts (shared across models and roles). We normalize weights within each role, average the two role means, and take the 2.5th and 97.5th percentiles as the 95\% confidence interval (Fig.~\ref{fig:inference}c). These intervals condition on the fitted models and exchange designs and omit refitting uncertainty.

\section{Experimental Setup}
\subsection{Datasets}
\textbf{FACED} \cite{chen2023faced} has 123 subjects and 28 videos (three per emotion in eight categories, four for Neutral). Each trial provides 30 one-second differential entropy (DE) windows ($32$ channels $\times$ $5$ frequency bands: $\delta,\theta,\alpha,\beta,\gamma$) and preprocessed 250~Hz EEG waveforms ($32\times 7500$). Only Neutral has an extra clip for the unused-stimulus control. FACED self-reports are used only for post hoc stratification.

\noindent\textbf{SEED-VII} \cite{jiang2025seedvii} has seven classes. All 20 subjects viewed 80 distinct clips across four sessions (20 clips each). Released linear dynamic system (LDS)-smoothed DE sequences ($62$ channels $\times$ $5$ bands) have 13--87 windows per trial; we sample eight approximately evenly spaced windows per trial.

\noindent\textbf{SEED-IV} \cite{zheng2019seediv} has four classes (Neutral, Sad, Fear, Happy). All 15 subjects viewed 72 distinct clips across three sessions (24 clips each, six per class per session). Released 4-s \texttt{de\_LDS} sequences ($62\times 5$) have 10--64 windows per trial (37,575 windows total). Notably, all 18 Neutral clips originate from a single documentary, motivating a non-Neutral sensitivity check. All three datasets use stimulus-assigned emotion categories as primary targets.

\subsection{Models and Training Protocol}
\noindent\textbf{Spectral-feature encoders.} Trial-mean DE inputs (310-d on SEED-VII/SEED-IV; 160-d on FACED) feed a multilayer perceptron (MLP; hidden widths 256--256--128, dropout 0.2) and a dynamical-graph channel encoder (DGCNN-style \cite{song2019dgcnn}; Chebyshev order $K=2$, 128 graph channels, dropout 0.5) on FACED ($32\times 5$) and SEED-IV ($62\times 5$). On SEED-IV, we evaluate both trial-mean DE and trial-balanced window-level DE training (averaging window softmax probabilities per trial).

\noindent\textbf{Raw-waveform and contrastive models (FACED).} We also train three supervised 250~Hz encoders on 1-s windows ($32\times 250$, z-scored within each subject--trial--channel): \textbf{EEGNet} \cite{lawhern2018eegnet} ($F_1=8, D=2$), \textbf{TSception} \cite{ding2022tsception} (28 lateral channels in 14 homologous left/right pairs), and \textbf{EEG Conformer} \cite{song2023conformer} (4-layer Transformer, 5 heads, dim.\ 40), using AdamW (lr $10^{-3}$, weight decay $10^{-4}$, batch 128, max.\ 6000 steps). We further evaluate the inter-subject contrastive model \textbf{CLISA} \cite{shen2023contrastive} per arm: Stage~1 pretrains a spatiotemporal convolutional neural network (CNN; 3000 steps, NT-Xent $\tau=0.07$) aligning distinct training subjects on the same clip and 1-s window; Stage~2 freezes the encoder, fits a training-only scaler, and trains an MLP head (3000 steps). Window probabilities are averaged per trial for validation (trial negative log-likelihood, NLL) and testing (S7).

\noindent\textbf{Splits and checkpoints.} FACED uses ten holdouts (98 training, 1 validation, 24 test; 109 distinct test subjects) with two training clips/class and locked swap tables across all six models; each arm fits its DE scaler on update data only and checks validation loss every 300 steps. SEED-VII uses four rotations under 20-fold cross-subject all-session leave-one-subject-out (LOSO) evaluation at step 6000 (rotation 0 primary, S2). SEED-IV uses 15 cross-subject all-session LOSO folds (13 training, 1 validation, 1 test) with within-session pairs (12 session--class blocks, 24 clips/arm) over three rotations covering all 72 clips (selected and step 6000).

\subsection{Statistical Implementation}
\noindent\textbf{FACED.} We average repeated paired differences across splits within each subject--video--role cell by global video ID, weight observed cells equally within each role, and resample subjects and global video IDs (5,000 draws; S2).

\noindent\textbf{SEED-VII and SEED-IV.} We resample 20 subjects and 7 class-pair blocks on SEED-VII (averaging four rotations per subject and class first), and 15 subjects and 12 session--class blocks on SEED-IV after averaging across three rotations per subject--block--role cell (S2).

\section{Results and Analysis}
\subsection{Architecture, Modality, and Contrastive Alignment on FACED}
\label{sec:res-faced}
\begin{table*}[t]
\caption{FACED CSEE across six models under the locked 10 splits. Selected: validation selection (step 300 for MLP; S7 for others); 6000 / 3000: fixed final checkpoint (CLISA uses 3000 pretrain + 3000 classifier steps). Controls: $F_b-F_u$ accuracy difference on common ($a$) and unused Neutral clips. CI: 95\% crossed-bootstrap CI for $\dswap$; pp: percentage points.}
\label{tab:arch}
\centering
\footnotesize\setlength{\tabcolsep}{2pt}\renewcommand{\arraystretch}{0.92}
\begin{tabular*}{\textwidth}{@{\extracolsep{\fill}}lllrrrrrr@{}}
\toprule
Paradigm / Modality & Model & Checkpoint & Exposed (\%) & Unexposed (\%) & $\dswap$ (pp) & 95\% CI & Pos.\ Splits & Common / Unused (pp) \\
\midrule
\multirow{4}{*}{Trial-mean DE} & \multirow{2}{*}{MLP} & Selected & \RFacedExposed & \RFacedUnexposed & \RFaced & \RFacedCI & 10/10 & \RMlpCtrlCom{} / \RMlpCtrlUn \\
 & & 6000 & \RFacedFinalExposed & \RFacedFinalUnexposed & \RFacedFinal & \RFacedFinalCI & 10/10 & \RMlpFinalCtrlCom{} / \RMlpFinalCtrlUn \\
\addlinespace[0.5pt]
 & \multirow{2}{*}{DGCNN-style} & Selected & \RGraphExposed & \RGraphUnexposed & \RGraph & \RGraphCI & 10/10 & \RGraphCtrlCom{} / \RGraphCtrlUn \\
 & & 6000 & \RGraphFinalExposed & \RGraphFinalUnexposed & \RGraphFinal & \RGraphFinalCI & 10/10 & \RGraphFinalCtrlCom{} / \RGraphFinalCtrlUn \\
\midrule
\multirow{6}{*}{Raw waveforms (250~Hz)} & \multirow{2}{*}{EEGNet} & Selected & \REegnetExposed & \REegnetUnexposed & \REegnet & \REegnetCI & 10/10 & \REegnetCtrlCom{} / \REegnetCtrlUn \\
 & & 6000 & \REegnetFinalExposed & \REegnetFinalUnexposed & \REegnetFinal & \REegnetFinalCI & 10/10 & \REegnetFinalCtrlCom{} / \REegnetFinalCtrlUn \\
\addlinespace[0.5pt]
 & \multirow{2}{*}{TSception} & Selected & \RTscepExposed & \RTscepUnexposed & \RTscep & \RTscepCI & 10/10 & \RTscepCtrlCom{} / \RTscepCtrlUn \\
 & & 6000 & \RTscepFinalExposed & \RTscepFinalUnexposed & \RTscepFinal & \RTscepFinalCI & 10/10 & \RTscepFinalCtrlCom{} / \RTscepFinalCtrlUn \\
\addlinespace[0.5pt]
 & \multirow{2}{*}{EEG Conformer} & Selected & \RConfExposed & \RConfUnexposed & \RConf & \RConfCI & 10/10 & \RConfCtrlCom{} / \RConfCtrlUn \\
 & & 6000 & \RConfFinalExposed & \RConfFinalUnexposed & \RConfFinal & \RConfFinalCI & 10/10 & \RConfFinalCtrlCom{} / \RConfFinalCtrlUn \\
\midrule
\multirow{2}{*}{Contrastive align.\ (250~Hz)} & \multirow{2}{*}{CLISA} & Selected & \RClisaExposed & \RClisaUnexposed & \RClisa & \RClisaCI & 10/10 & \RClisaCtrlCom{} / \RClisaCtrlUn \\
 & & 3000 & \RClisaFinalExposed & \RClisaFinalUnexposed & \RClisaFinal & \RClisaFinalCI & 10/10 & \RClisaFinalCtrlCom{} / \RClisaFinalCtrlUn \\
\bottomrule
\end{tabular*}
\end{table*}

\begin{figure}[t]
\centering
\includegraphics[width=0.93\columnwidth]{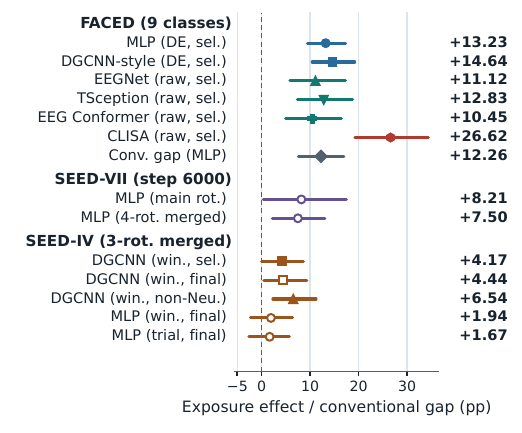}
\caption{CSEE estimates across FACED, SEED-VII, and SEED-IV (3-rotation merged) in pp. Filled/open markers: selected/step-6000 checkpoints; gray diamond: FACED conventional seen--unseen gap. Bars: conditional 95\% CIs; dashed line: zero.}
\label{fig:forest}
\end{figure}

Table~\ref{tab:arch} and Fig.~\ref{fig:forest} reveal two overarching patterns on FACED. First, the exposure advantage is consistent across input modalities and supervised architectures: all five supervised encoders yield positive $\dswap$ in every split, spanning \RConf{} to \RGraph{}~pp (selected) and persisting at step 6000. Because the 250~Hz waveform models use raw inputs standardized strictly within each subject--trial--channel---without trial-mean DE or cross-trial scaling---their comparable effects (\RConf{} to \RTscep{}~pp) rule out DE compression and scaler leakage as primary causes (matching the MLP shared-scaler \RCommon{}~pp and non-Neutral \RNoNeutral{}~pp checks). Neither spatiotemporal convolutions (EEGNet), hemispheric asymmetry kernels (TSception), nor self-attention (EEG Conformer) inherently suppress stimulus dependence.

Second, inter-subject contrastive alignment (CLISA) sharply amplifies the effect: exposed accuracy rises to \RClisaExposed\% while unexposed accuracy stays near nine-class chance (\RClisaUnexposed\% vs.\ 11.11\%), more than doubling $\dswap$ to \RClisa{}~pp (\RClisaCI; \RClisaFinal{}~pp at step 3000). Because Stage~1 pulls together different subjects viewing the same clip and 1-s window, it rewards any time-locked, stimulus-evoked EEG pattern shared across viewers regardless of transfer to new clips. Confirming Sec.~\ref{sec:rel-cross}, a method that looks far stronger under subject-only holdout can owe its gain almost entirely to familiar stimuli.

On shared clips, $F_b-F_u$ differences remain small across the supervised models (\RMlpFinalCtrlCom{} to \REegnetFinalCtrlCom{}~pp), indicating minimal arm drift; CLISA shows modest control variation (\RClisaCtrlCom{} / \RClisaFinalCtrlCom{}~pp), reflecting sensitivity of contrastive embeddings to the training-clip pool. A separately fitted conventional MLP yields a seen--unseen gap of \ROrig{}~pp (\ROrigCI; paired diff.\ vs.\ CSEE \RPaired{}~pp, \RPairedCI; S2), showing that fixed stimulus difficulty alone cannot explain the FACED seen--unseen drop.

\subsection{Cross-Dataset Synthesis: Stimulus Structure and Model Capacity}
CSEE replications on SEED-VII and SEED-IV confirm that exposure dependence extends beyond FACED, while its magnitude reflects benchmark structure and model capacity (Fig.~\ref{fig:forest}; S3). On SEED-VII (step 6000), the MLP yields a directionally consistent advantage of \RSeedMain{}~pp (\RSeedMainCI; \RSeedMerged{}~pp over four rotations), smaller than on FACED (\RFacedFinal{}~pp). On SEED-IV (3-rotation merged), outcomes diverge by architecture and granularity: window-level DGCNN shows clear positive effects (\RSeedIVDgcnnWinSel{}~pp selected; \RSeedIVDgcnnWinFinal{}~pp at step 6000) and trial-mean DGCNN shifts predictive calibration ($\Delta\mathrm{NLL}=\RSeedIVDgcnnTrialSelNll$, \RSeedIVDgcnnTrialSelNllCI), whereas the shallow MLP yields small, zero-spanning accuracy contrasts.

Three structural factors explain this cross-dataset gradient. First, \emph{per-class stimulus diversity}: FACED separates nine fine-grained classes using only two training clips per class (high single-clip leverage), whereas SEED-IV has four coarse classes with six training clips per class across three sessions. Second, \emph{stimulus-source homogeneity}: all 18 SEED-IV Neutral clips come from one documentary; excluding Neutral raises window-level DGCNN from \RSeedIVDgcnnWinSel{} to \RSeedIVDgcnnWinNoNeuSel{}~pp (\RSeedIVDgcnnWinNoNeuSelCI), consistent with shared source material attenuating seen--unseen contrast. Third, \emph{capacity and temporal granularity}: under SEED-IV's broader clip pool, capturing clip-specific regularities requires stronger graph structure and window-level resolution. This architecture- and dataset-dependent pattern confirms that CSEE diagnoses genuine exposure sensitivity rather than a uniform protocol artifact.

\begin{figure*}[t]
\centering
\includegraphics[width=0.88\textwidth]{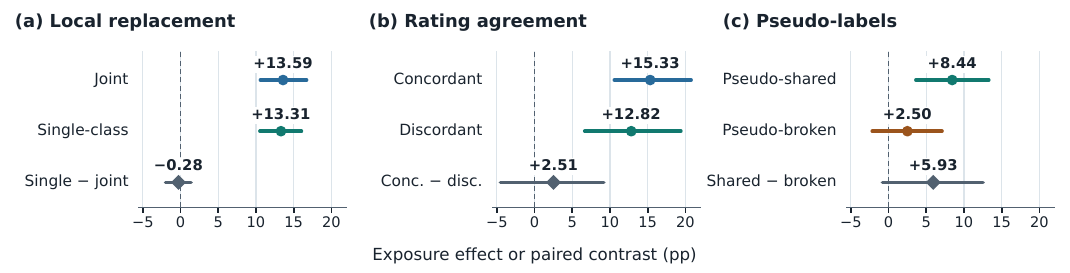}
\caption{FACED exposure diagnostics (pp): (a) single-class vs.\ joint replacement (arm-specific scalers); (b) concordant vs.\ discordant self-report ratings; (c) shared vs.\ block-shuffled pseudo-labels. Circles: exposure advantages; diamonds: paired contrasts. Bars: conditional 95\% CIs.}
\label{fig:mechanisms}
\end{figure*}

\subsection{Diagnostic Analysis of Exposure Mechanisms}
\label{sec:single-class}
To probe what drives and bounds the FACED exposure advantage, Fig.~\ref{fig:mechanisms} and Fig.~S1 evaluate four controls on the DE MLP (protocols in S4--S6).

\noindent\textbf{Local single-class replacement (Fig.~\ref{fig:mechanisms}a).} Swapping only one class ($b_j \leftrightarrow u_j$) yields \RSingleOwn{}~pp (\RSingleOwnCI), matching the identically weighted joint swap (\RJointMatched{}~pp; paired diff.\ \RSingleOwnDiff{}~pp, \RSingleOwnDiffCI; S4). Multi-class perturbation is thus unnecessary to trigger large exposure gains, though nonzero non-target shifts under reference scaling (S4) show that global decision boundaries can still move.

\noindent\textbf{Self-report agreement (Fig.~\ref{fig:mechanisms}b).} On non-Neutral trials stratified by rating rank, the advantage persists on \emph{discordant} trials where another emotion outranked the assigned label (\RRatingLow{}~pp vs.\ \RRatingHigh{}~pp concordant; paired diff.\ \RRatingDiff{}~pp, \RRatingDiffCI). Exposure gains are thus not confined to self-report concordant trials, though ratings neither exhaust affective experience nor isolate an internal pathway.

\noindent\textbf{Pseudo-label controls (Fig.~\ref{fig:mechanisms}c).} Grouping the 24 non-Neutral clips into three balanced pseudo-classes with a fixed cross-subject map yields \RPseudoShared{}~pp (\RPseudoSharedCI; positive in all 10 realizations), dropping to \RPseudoBroken{}~pp (\RPseudoBrokenCI) when training labels are permuted per subject (paired diff.\ \RPseudoDiff{}~pp, \RPseudoDiffCI). Consistent cross-subject stimulus--label association thus suffices for exposure gains beyond original emotion categories, while the zero-spanning paired CI precludes claiming broken-map effects vanish.

\noindent\textbf{Temporal and spectral cues (Fig.~S1, S6).} Within-emotion video-ID probing stays well above 50\% chance across disjoint 5-s segments (62.63\% vs.\ 75.15\% matched, a \RTimeGap{}~pp segment-transfer cost), and a seen--unseen gap persists using beta and gamma bands alone (S6). Stimulus-associated signatures are thus neither confined to isolated time-locked instants nor to low-frequency artifacts, explaining why spectral and raw-waveform encoders alike exploit them.

\section{Discussion and Conclusion}
A cue that aids familiar stimuli can become a shortcut on unfamiliar media. Joint holdout measures transfer to new subjects and stimuli, while probes test decodability; CSEE complements both by isolating training-exposure effects on identical held-out trials.

The exposure advantage is relative to a class-matched substitute and leaves the internal pathway unresolved. Although FACED spans six models across DE features, raw waveforms, and contrastive alignment, limited stimuli per class on FACED, modest subject counts on SEED-VII (20) and SEED-IV (15), and single-source Neutral clips on SEED-IV bound precision (S8). We recommend reporting new-subject and new-stimulus generalization separately, pairing conventional seen--unseen gaps with a same-trial control such as CSEE.

{\renewcommand{\baselinestretch}{0.94}
\bibliographystyle{IEEEtran}
\bibliography{refs}}

\begin{thebibliography}{10}
\providecommand{\url}[1]{#1}
\csname url@samestyle\endcsname
\providecommand{\newblock}{\relax}
\providecommand{\bibinfo}[2]{#2}
\providecommand{\BIBentrySTDinterwordspacing}{\spaceskip=0pt\relax}
\providecommand{\BIBentryALTinterwordstretchfactor}{4}
\providecommand{\BIBentryALTinterwordspacing}{\spaceskip=\fontdimen2\font plus
\BIBentryALTinterwordstretchfactor\fontdimen3\font minus
  \fontdimen4\font\relax}
\providecommand{\BIBforeignlanguage}[2]{{%
\expandafter\ifx\csname l@#1\endcsname\relax
\typeout{** WARNING: IEEEtran.bst: No hyphenation pattern has been}%
\typeout{** loaded for the language `#1'. Using the pattern for}%
\typeout{** the default language instead.}%
\else
\language=\csname l@#1\endcsname
\fi
#2}}
\providecommand{\BIBdecl}{\relax}
\BIBdecl

\bibitem{bendrich2022feature}
N.~Bendrich, P.~Kumar, and E.~Scheme, ``Feature selection for continuous
  within- and cross-user {EEG}-based emotion recognition,'' \emph{Sensors},
  vol.~22, no.~23, p. 9282, 2022.

\bibitem{shen2023contrastive}
X.~Shen, X.~Liu, X.~Hu, D.~Zhang, and S.~Song, ``Contrastive learning of
  subject-invariant {EEG} representations for cross-subject emotion
  recognition,'' \emph{IEEE Transactions on Affective Computing}, vol.~14,
  no.~3, pp. 2496--2511, 2023.

\bibitem{chang2025multiscale}
J.~Chang, Z.~Zhang, Y.~Qian, and P.~Lin, ``Multi-scale hyperbolic contrastive
  learning for cross-subject {EEG} emotion recognition,'' \emph{IEEE
  Transactions on Affective Computing}, vol.~16, no.~3, pp. 1716--1731, 2025.

\bibitem{shen2025dynamic}
X.~Shen, R.~Gan, K.~Wang, S.~Yang, Q.~Zhang, Q.~Liu, D.~Zhang, and S.~Song,
  ``Dynamic-attention-based {EEG} state transition modeling for emotion
  recognition,'' \emph{IEEE Transactions on Affective Computing}, vol.~16,
  no.~4, pp. 3552--3568, 2025.

\bibitem{chen2021msmda}
H.~Chen, M.~Jin, Z.~Li, C.~Fan, J.~Li, and H.~He, ``{MS-MDA}: Multisource
  marginal distribution adaptation for cross-subject and cross-session {EEG}
  emotion recognition,'' \emph{Frontiers in Neuroscience}, vol.~15, p. 778488,
  2021.

\bibitem{apicella2024toward}
A.~Apicella, P.~Arpaia, G.~D'Errico, D.~Marocco, G.~Mastrati, N.~Moccaldi, and
  R.~Prevete, ``Toward cross-subject and cross-session generalization in
  {EEG}-based emotion recognition: Systematic review, taxonomy, and methods,''
  \emph{Neurocomputing}, vol. 604, p. 128354, 2024.

\bibitem{morenoalcayde2024sneaky}
Y.~Moreno-Alcayde, V.~J. Traver, and L.~A. Leiva, ``Sneaky emotions: Impact of
  data partitions in affective computing experiments with brain-computer
  interfacing,'' \emph{Biomedical Engineering Letters}, vol.~14, no.~1, pp.
  103--113, 2024.

\bibitem{pandilova2026participant}
E.~Pandilova, A.~Stojmenski, I.~Chorbev, M.~Petrov, I.~Kitanovski, and
  D.~Trajanov, ``Participant identity and evaluation leakage in {EEG}-based
  emotion recognition,'' \emph{Frontiers in Neuroinformatics}, vol.~20, p.
  1953177, 2026.

\bibitem{xu2026howmuch}
H.~Xu and K.~N. Plataniotis, ``How much of cross-subject {EEG} emotion
  recognition is stimulus memorization?'' arXiv:2610.28422, 2026.

\bibitem{gerster2026stimulus}
M.~Gerster, E.~Sirotina, A.~Orlovskii, A.~Hertz, J.~Champaud, D.~Guarino, and
  S.~Tulli, ``Stimulus identity rather than emotion drives {EEG} classification
  on the {FACED} dataset,'' \emph{bioRxiv}, 2026, doi:
  10.64898/2026.06.12.731889.

\bibitem{kilgallen2024learning}
J.~A. Kilgallen, B.~A. Pearlmutter, and J.~M. Siskind, ``Learning exemplar
  representations in single-trial {EEG} category decoding,'' in \emph{2024 35th
  Irish Signals and Systems Conference (ISSC)}, 2024, pp. 1--6.

\bibitem{geirhos2020shortcut}
R.~Geirhos, J.-H. Jacobsen, C.~Michaelis, R.~Zemel, W.~Brendel, M.~Bethge, and
  F.~A. Wichmann, ``Shortcut learning in deep neural networks,'' \emph{Nature
  Machine Intelligence}, vol.~2, no.~11, pp. 665--673, 2020.

\bibitem{hewitt2019designing}
J.~Hewitt and P.~Liang, ``Designing and interpreting probes with control
  tasks,'' in \emph{Proceedings of the 2019 Conference on Empirical Methods in
  Natural Language Processing and the 9th International Joint Conference on
  Natural Language Processing (EMNLP-IJCNLP)}, 2019, pp. 2733--2743.

\bibitem{ojala2010permutation}
M.~Ojala and G.~C. Garriga, ``Permutation tests for studying classifier
  performance,'' \emph{Journal of Machine Learning Research}, vol.~11, pp.
  1833--1863, 2010.

\bibitem{judd2012treating}
C.~M. Judd, J.~Westfall, and D.~A. Kenny, ``Treating stimuli as a random factor
  in social psychology: A new and comprehensive solution to a pervasive but
  largely ignored problem,'' \emph{Journal of Personality and Social
  Psychology}, vol. 103, no.~1, pp. 54--69, 2012.

\bibitem{westfall2014statistical}
J.~Westfall, D.~A. Kenny, and C.~M. Judd, ``Statistical power and optimal
  design in experiments in which samples of participants respond to samples of
  stimuli,'' \emph{Journal of Experimental Psychology: General}, vol. 143,
  no.~5, pp. 2020--2045, 2014.

\bibitem{owen2007pigeonhole}
A.~B. Owen, ``The pigeonhole bootstrap,'' \emph{The Annals of Applied
  Statistics}, vol.~1, no.~2, pp. 386--411, 2007.

\bibitem{chen2023faced}
J.~Chen, X.~Wang, C.~Huang, X.~Hu, X.~Shen, and D.~Zhang, ``A large
  finer-grained affective computing {EEG} dataset,'' \emph{Scientific Data},
  vol.~10, p. 740, 2023.

\bibitem{jiang2025seedvii}
W.-B. Jiang, X.-H. Liu, W.-L. Zheng, and B.-L. Lu, ``{SEED-VII}: A multimodal
  dataset of six basic emotions with continuous labels for emotion
  recognition,'' \emph{IEEE Transactions on Affective Computing}, vol.~16,
  no.~2, pp. 969--985, 2025.

\bibitem{zheng2019seediv}
W.-L. Zheng, W.~Liu, Y.~Lu, B.-L. Lu, and A.~Cichocki, ``{EmotionMeter}: A
  multimodal framework for recognizing human emotions,'' \emph{IEEE
  Transactions on Cybernetics}, vol.~49, no.~3, pp. 1110--1122, 2019.

\bibitem{song2019dgcnn}
T.~Song, W.~Zheng, P.~Song, and Z.~Cui, ``{EEG} emotion recognition using
  dynamical graph convolutional neural networks,'' \emph{IEEE Transactions on
  Affective Computing}, vol.~11, no.~3, pp. 532--541, 2020.

\bibitem{lawhern2018eegnet}
V.~J. Lawhern, A.~J. Solon, N.~R. Waytowich, S.~M. Gordon, C.~P. Hung, and
  B.~J. Lance, ``{EEGNet}: A compact convolutional neural network for
  {EEG}-based brain--computer interfaces,'' \emph{Journal of Neural
  Engineering}, vol.~15, no.~5, p. 056013, 2018.

\bibitem{ding2022tsception}
Y.~Ding, N.~Robinson, S.~Zhang, Q.~Zeng, and C.~Guan, ``{TSception}: Capturing
  temporal dynamics and spatial asymmetry from {EEG} for emotion recognition,''
  \emph{IEEE Transactions on Affective Computing}, vol.~14, no.~4, pp.
  2238--2250, 2023.

\bibitem{song2023conformer}
Y.~Song, Q.~Zheng, B.~Liu, and X.~Gao, ``{EEG} conformer: Convolutional
  transformer for {EEG} decoding and visualization,'' \emph{IEEE Transactions
  on Neural Systems and Rehabilitation Engineering}, vol.~31, pp. 710--719,
  2023.

\bibitem{phipson2010permutation}
B.~Phipson and G.~K. Smyth, ``Permutation p-values should never be zero:
  Calculating exact p-values when permutations are randomly drawn,''
  \emph{Statistical Applications in Genetics and Molecular Biology}, vol.~9,
  no.~1, p. Article 39, 2010.

\end{thebibliography}

\twocolumn[\begin{center}{\LARGE\bfseries Supplementary Material\par}\vspace{0.8em}\end{center}]
\begingroup
\small
\setcounter{section}{0}
\setcounter{figure}{0}
\setcounter{table}{0}
\renewcommand{\thesection}{S\arabic{section}}
\renewcommand{\thefigure}{S\arabic{figure}}
\renewcommand{\thetable}{S\arabic{table}}

\section{Data and Preprocessing}
\textbf{FACED} \cite{chen2023faced}: 123 participants (hereafter subjects; 109 unique test), 28 videos, nine emotions. We use the released differential entropy (DE; 32 channels $\times$ 5 frequency bands: $\delta,\theta,\alpha,\beta,\gamma$, 30 one-second windows), averaged within trial or segment. The provider's code checks units over the recording, then processes 30-s epochs separately (including independent component analysis, ICA, and filtering); DE band filtering precedes windowing. We verified the cache against released DE, not the raw-to-release execution. Five-second segments are thus not isolated upstream. The eight-class sensitivity omits consecutive Neutral videos 13--16.

\textbf{SEED-VII} \cite{jiang2025seedvii}: 20 subjects, 80 clips, seven assigned categories (not continuous ratings). The cache matches released linear dynamic system (LDS)-smoothed \texttt{de\_LDS\_1}--\texttt{de\_LDS\_80}, not unsmoothed DE. We average eight evenly spaced windows (5 bands $\times$ 62 channels) per trial, without per-subject normalization. Same-session matching controls stimulus-material group, not acquisition time or drift.

\textbf{SEED-IV} \cite{zheng2019seediv}: 15 subjects, three sessions $\times$ 24 clips = 72 unique clips (six per class per session across four emotions: Neutral, Sad, Fear, Happy). We use released 4-s \texttt{de\_LDS} windows (62 channels $\times$ 5 bands; 10--64 windows/trial, 37,575 windows total). All 18 Neutral clips originate from one documentary (\emph{A Bite of China}), so we also report non-Neutral 3-class sensitivity.

\section{Access, Estimands and Inference}
In Table~\ref{tab:access}, $T$ is the update-subject set, $S$ is the arm's training stimulus set (18 clips on FACED, 14 on SEED-VII, 24 on SEED-IV), and $Z_j$ is the conventional seen set. For these CSEE runs, $A_c=\{a_c\}$. Models train from scratch. Assigned emotions supervise updates and validation except where noted (S5--S6). Scalers use no labels.

\begin{table}[!ht]
\caption{Data access by protocol and fold. Entries pair subjects with video sets or counts. $T$: subjects used for parameter updates; $S$: arm-specific training videos; $Z_j$: conventional seen videos; $\{a_c\}_c$: shared training videos. See S4 and S7 for exceptions.}
\label{tab:access}
\centering\footnotesize\setlength{\tabcolsep}{3pt}\renewcommand{\arraystretch}{0.92}
\begin{tabularx}{\columnwidth}{@{}l l l >{\raggedright\arraybackslash}X l@{}}
\toprule
Protocol & Train & Val. & Scaler fit & Test \\
\midrule
FACED CSEE & $98\times S$ & $1\times S$ & $T\times S$ or $T\times\{a_c\}_c$ & $24\times28$ \\
Conventional & $98\times Z_j$ & $1\times Z_j$ & $T\times Z_j$ & $24\times28$ \\
SEED-VII & $18\times S$ & $1\times S$ & $T\times S$ or $T\times\{a_c\}_c$ & $1\times80$ \\
SEED-IV & $13\times S$ & $1\times S$ & $T\times S$ or $T\times\{a_c\}_c$ & $1\times72$ \\
Temporal & $98\times18$ & none & train segment only & $24\times18$ or $24\times10$ (S6) \\
\bottomrule
\end{tabularx}
\end{table}

FACED exchange tables use seed $36000+j$. Table~\ref{tab:seed-rotations} gives the four fixed SEED-VII rotations. CSEE pairs share initialization and update schedule. FACED checks validation cross-entropy on each arm's own clips every 300 steps through 6000. All FACED Real multilayer perceptron (MLP) arms selected step 300. Separate scalers can transform the same DE differently.

\textbf{SEED-VII checkpoint boundary.} The historical step 300 minimizes pooled validation cross-entropy over both arms and all 20 LOSO folds of rotation 0: every outer target appeared as a labeled validator in another fold, and each arm's held-out exchange videos entered selection via the opposite arm. The step was reused for other rotations and the shared-scaler arm. This is checkpoint leakage, not within-fold gradient or scaler exposure. Fixed step 6000 bypasses selection.

\textbf{Conventional comparison.} A separately fitted model $G_j$ shares the CSEE test grid, not its training set or roles. A video (including CSEE common videos) is conventionally seen only if in $Z_j$ (18 seen, 10 unseen). Let $J_{svr}$ be splits testing $(s,v)$ in conventional role $r$, and $K_r=\{(s,v):J_{svr}\ne\varnothing\}$. Then
\begin{align*}
\bar C_r(s,v)&=|J_{svr}|^{-1}\!\sum_{j\in J_{svr}}
  \mathbf 1\{G_j(X_{sv})=y_v\},\\
D_{\mathrm{orig}}&=\operatorname{mean}_{K_{\rm seen}}\bar C_{\rm seen}
 -\operatorname{mean}_{K_{\rm unseen}}\bar C_{\rm unseen}.
\end{align*}
For the CSEE arms themselves, with identical within-role cell weights wherever a role appears and equal role weights,
\begin{align*}
\dswap&=(g_b+g_u)/2,\\
g_b&=A(F_b,b)-A(F_b,u),\quad
 g_u=A(F_u,u)-A(F_u,b).
\end{align*}
An additive video-difficulty term cancels in the paired contrast; model--video interactions need not. The identity does not equate the exchange gap with the gap for $G_j$. Their comparison calibrates magnitude, not independent validation, equivalence, or a decomposition.

\textbf{Crossed-bootstrap pseudocode (FACED).}
(1) Pair within split, then average repeats at each $(s,v,r)$ by global video ID.
(2) In each of 5000 draws (seed 1), resample subjects and video IDs independently with replacement at their original sample sizes; keep counts $m_s,n_v$.
(3) Weight observed cells by $m_sn_v$, normalize within role by the sum of these weights, then average exchange roles equally. Share counts across models and roles (all four roles before subtracting swap minus conventional).
(4) Take the 2.5th and 97.5th percentiles.

Sensitivities fix one axis at unit weights or resample videos within emotion at the original class sizes (same point weights). SEED-VII resamples subject and class-pair blocks, averaging rotations within subject and class first. Intervals condition on fitted models, splits and tables: they omit refitting uncertainty and do not establish generalization to a new stimulus library. FACED has three videos per non-Neutral class. Overlapping splits describe rather than test sensitivity and do not isolate seed from table variability.

\section{Exposure Estimates and Sensitivities}
\noindent\textbf{FACED estimates and sensitivities.} Entries give estimates and conditional 95\% bootstrap confidence intervals in percentage points (pp). Resampling-only rows show intervals alone.\par
{\footnotesize\setlength{\tabcolsep}{3pt}
\begin{tabular}{@{}ll@{}}
\toprule
Real MLP, shared video-ID counts & \RFaced{} \RFacedCI \\
\quad Subject only / video only & \RSubCI{} / \RVideoCI \\
\quad Video draw within class & \RStratCI \\
Shared scaler & \RCommon{} \RCommonCI \\
No Neutral & \RNoNeutral{} \RNoNeutralCI \\
Fixed step 6000 & \RFacedFinal{} \RFacedFinalCI \\
Video-aligned conventional gap & \ROrig{} \ROrigCI \\
Swap minus conventional (paired) & \RPaired{} \RPairedCI \\
\bottomrule
\end{tabular}\par}
\noindent Role gaps: $b$ $+12.34$ pp, $u$ $+14.11$ pp; common $-0.52$ pp, never-used $-4.63$ pp. All ten Real MLP splits were positive (descriptive). DGCNN-style selected step 300 in 11 of 20 fits (range: 300--2100).

\textbf{SEED-VII (pp; fixed step 6000).} Rotation 0: \RSeedMain{} \RSeedMainCI; shared scaler: \RSeedCommon{} \RSeedCommonCI; four rotations: \RSeedMerged{} \RSeedMergedCI. Directionally consistent evidence, but limited precision; the shared-scaler interval includes zero. Historical pooled selection ($+6.79$ pp at step 300) is diagnostic only.

\textbf{SEED-IV (3-rotation merged, 15 subjects).} Each of the 12 (session, class) cells holds 6 clips, cycled across three rotations $(a,b,u)$ covering all 72 clips. Window-level runs sample trial slots uniformly with a shared slot/position RNG stream across arms, then average window probabilities per trial. Inference resamples 15 subjects and 12 (session, class) blocks after averaging rotations within each subject--block--role cell. Null checks on folds 0--1 yielded zero weight difference and zero prediction discrepancy for both MLP and DGCNN. Table~\ref{tab:seediv} details accuracy, non-Neutral sensitivity, and continuous probability metrics.\par
\begin{table*}[t]
\caption{SEED-IV 3-rotation merged CSEE ($\dswap$ in percentage points, pp; negative log-likelihood $\Delta\mathrm{NLL}$ in nats, negative favors exposed).}
\label{tab:seediv}
\centering\footnotesize\setlength{\tabcolsep}{3pt}\renewcommand{\arraystretch}{0.92}
\begin{tabular*}{\textwidth}{@{\extracolsep{\fill}}lllrrr@{}}
\toprule
Model / Granularity & Scaler & Checkpoint & 4-class $\dswap$ (95\% CI) & Non-Neutral $\dswap$ (95\% CI) & $\Delta\mathrm{NLL}$ (95\% CI) \\
\midrule
DGCNN (window) & Own & Selected & \RSeedIVDgcnnWinSel{} \RSeedIVDgcnnWinSelCI & \RSeedIVDgcnnWinNoNeuSel{} \RSeedIVDgcnnWinNoNeuSelCI & \RSeedIVDgcnnWinSelNll{} \RSeedIVDgcnnWinSelNllCI \\
 & Own & 6000 & \RSeedIVDgcnnWinFinal{} \RSeedIVDgcnnWinFinalCI & \RSeedIVDgcnnWinNoNeuFinal{} \RSeedIVDgcnnWinNoNeuFinalCI & \RSeedIVDgcnnWinFinalNll{} \RSeedIVDgcnnWinFinalNllCI \\
 & Shared & 6000 & \RSeedIVDgcnnWinComFinal{} \RSeedIVDgcnnWinComFinalCI & --- & \RSeedIVDgcnnWinComFinalNll{} \RSeedIVDgcnnWinComFinalNllCI \\
DGCNN (trial) & Own & Selected & \RSeedIVDgcnnTrialSel{} \RSeedIVDgcnnTrialSelCI & \RSeedIVDgcnnTrialNoNeuSel{} \RSeedIVDgcnnTrialNoNeuSelCI & \RSeedIVDgcnnTrialSelNll{} \RSeedIVDgcnnTrialSelNllCI \\
 & Own & 6000 & \RSeedIVDgcnnTrialFinal{} \RSeedIVDgcnnTrialFinalCI & --- & \RSeedIVDgcnnTrialFinalNll{} \RSeedIVDgcnnTrialFinalNllCI \\
MLP (window) & Own & Selected & \RSeedIVMlpWinSel{} \RSeedIVMlpWinSelCI & --- & \RSeedIVMlpWinSelNll{} \RSeedIVMlpWinSelNllCI \\
 & Own & 6000 & \RSeedIVMlpWinFinal{} \RSeedIVMlpWinFinalCI & \RSeedIVMlpWinNoNeuFinal{} \RSeedIVMlpWinNoNeuFinalCI & \RSeedIVMlpWinFinalNll{} \RSeedIVMlpWinFinalNllCI \\
MLP (trial) & Own & 6000 & \RSeedIVMlpTrialFinal{} \RSeedIVMlpTrialFinalCI & \RSeedIVMlpTrialNoNeuFinal{} \RSeedIVMlpTrialNoNeuFinalCI & \RSeedIVMlpTrialFinalNll{} \RSeedIVMlpTrialFinalNllCI \\
\bottomrule
\end{tabular*}
\end{table*}

\section{Local Replacement and Self-Reports}
\textbf{Single-class replacement.} $F_B$ and $F_j$ fit their own scalers on $T\times B$ and $T\times B^{(j)}$, respectively. Neither model accesses its held-out clip through updates, validation, or scaling. At step 300, single replacement gives \RSingleOwn{}~pp \RSingleOwnCI{} and the joint swap gives \RJointMatched{}~pp \RJointMatchedCI{} on identical exchange keys (paired difference \RSingleOwnDiff{}~pp \RSingleOwnDiffCI). At fixed step 6000, the single replacement gives \RSingleOwnFinal{}~pp \RSingleOwnFinalCI. The point estimate averages subjects within split, then splits, classes, and roles equally. The 5000 bootstrap draws share one set of exponential subject and global video-ID weights across models, splits and roles, normalizing video weights within class and role; differences are taken within draws. This is distinct from S2's cell-equal multinomial analysis.

\textbf{Reference-scaler sensitivity.} With both scalers fitted on $T\times B$, $F_j$ accesses $b_j$ through scaling but not updates or validation. The resulting \RSingleRef{}~pp \RSingleRefCI{} is a sensitivity, not the headline estimate. Under this diagnostic the signed and mean absolute changes on other classes' exchangeable stimuli are $-0.07$ and $5.46$ pp, respectively.

\textbf{Exploratory rating diagnostic.} Join by subject and video ID. Of \RRatingExchangeN{} unique exchange subject--video cells, we exclude \RRatingNeutralN{} Neutral, \RRatingTieN{} tied and \RRatingMissingN{} with missing ratings. Discordant (another emotion rated higher): \RRatingLowN{} cells; concordant (assigned emotion rated highest): \RRatingHighN{} cells. Each group covers the same \RRatingCommonSub{} subjects, \RRatingCommonVideo{} videos and all \RRatingCommonRole{} video--role combinations. Average repeat differences within cells, then subjects within video and role; weight videos and roles equally. Share bootstrap counts across groups and roles. Gaps (pp): discordant \RRatingLow{} \RRatingLowCI; concordant \RRatingHigh{} \RRatingHighCI. Restricting both groups to common video--role support in every draw changes support in only \RRatingOmittedDraws{}/5000 draws; the paired gap remains \RRatingCommonDiff{}~pp \RRatingCommonDiffCI{} to two decimals. Ratings do not exhaust affective experience; the comparison does not identify a pathway.

\section{Pseudo-Label Controls}
Each pseudo-class contains one video from each non-Neutral emotion. Shared uses a fixed map across subjects. Broken separately permutes each training subject's trial labels across the union of both arms' training videos. Both models use that subject's permuted map, including for validation, and test labels stay fixed. Gaps (pp): shared \RPseudoShared{} \RPseudoSharedCI, broken \RPseudoBroken{} \RPseudoBrokenCI, and paired difference \RPseudoDiff{} \RPseudoDiffCI. The pseudo-classes still differ descriptively in mean self-reported valence and arousal. Breaking the map also weakens supervision predictability. The paired interval includes zero. The ten distinct maps vary jointly with splits and seeds.

\begin{table}[!ht]
\caption{SEED-VII stimulus assignments by emotion and rotation (S2). Each cell lists release video IDs in $(a_c,b_c,u_c)$ order: shared clip, Model B's exchange clip, Model U's exchange clip.}
\label{tab:seed-rotations}
\centering\footnotesize\setlength{\tabcolsep}{3pt}\renewcommand{\arraystretch}{0.92}
\begin{tabular}{@{}lcccc@{}}
\toprule
Emotion & Rotation 0 & Rotation 1 & Rotation 2 & Rotation 3 \\
\midrule
Anger & 5, 21, 30 & 6, 30, 31 & 15, 31, 40 & 16, 40, 21 \\
Disgust & 70, 8, 13 & 71, 13, 18 & 80, 18, 3 & 61, 3, 8 \\
Fear & 54, 33, 38 & 57, 38, 23 & 44, 23, 28 & 47, 28, 33 \\
Happy & 60, 76, 65 & 41, 65, 66 & 50, 66, 75 & 51, 75, 76 \\
Neutral & 24, 2, 9 & 27, 9, 12 & 34, 12, 19 & 37, 19, 2 \\
Sad & 7, 69, 72 & 14, 72, 79 & 17, 79, 62 & 4, 62, 69 \\
Surprise & 35, 52, 59 & 36, 59, 42 & 25, 42, 49 & 26, 49, 52 \\
\bottomrule
\end{tabular}
\end{table}

\section{Time and Frequency}
We fit video-ID probes by training segment and emotion. The test emotion selects the probe, which scores the same videos in new subjects. In Fig.~\ref{fig:temporal}, $G$ measures a segment-change cost (whole-trial reference 0.7495). With the training segment fixed, cross-segment accuracy $O$ exceeds the within-subject, within-class shuffle null ($p=1/201$, 200 permutations) \cite{phipson2010permutation}. The emotion probe trained on seen videos gives $G_Y=+0.0012\pm0.0077$ on unseen videos. Video-ID decoding reaches 24.2\% in delta and 8.0\% in gamma.

\textbf{Spectral diagnostic.} We normalize each subject over all 28 clips and evaluate a conventional MLP on seen and unseen clips from held-out subjects. We average $M=(A_{\mathrm{seen}}-A_{\mathrm{unseen}})/(A_{\mathrm{seen}}-1/C)$ over folds with $A_{\mathrm{seen}}-1/C\ge 0.05$. The beta+gamma retrain yields $M=0.66$.

\begin{figure}[!ht]
\centering
\includegraphics[width=0.78\columnwidth]{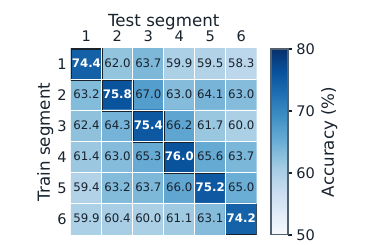}
\caption{FACED video-ID accuracy on held-out subjects, averaged over five splits; chance is 50\%. Rows and columns index the six 5-s training and test segments. Boxed diagonal cells contribute to the matched-segment mean $D$; off-diagonal cells contribute to the cross-segment mean $O$. $G=D-O$ is the difference in percentage points.}
\label{fig:temporal}
\end{figure}

\section{Strict CSEE Raw-Waveform and Contrastive Protocols on FACED}
The three supervised waveform encoders train from scratch under the exact locked 10 splits, swap tables, initialization, window-batch schedules, and 6000-step AdamW budget ($lr=10^{-3}, wd=10^{-4}$). Inputs are 1-s windows ($32\times 250$ at 250~Hz) from released \texttt{Processed\_data}, z-scored strictly within each (subject, trial, channel) over its 7,500 samples so both arms receive identical raw test tensors without cross-trial statistics. \textbf{EEGNet} \cite{lawhern2018eegnet} uses $F_1=8, D=2$ with kernel length 64. \textbf{TSception} \cite{ding2022tsception} drops the four midline channels (Fz, Cz, Pz, Oz) and reorders the remaining 28 channels into 14 homologous left/right pairs. \textbf{EEG Conformer} \cite{song2023conformer} uses a 40-dim spatiotemporal patch embedder and a 4-layer, 5-head pre-norm Transformer. Window softmax probabilities are averaged per trial for validation selection (trial NLL, every 300 steps; selected: EEGNet \REegnetSteps{}, TSception \RTscepSteps{}, EEG Conformer \RConfSteps{}) and testing. (An earlier exploratory run normalized per trial and scored six 1-s windows; main claims use the strict CSEE runs above.)

\textbf{CLISA contrastive protocol} \cite{shen2023contrastive}. Under the identical locked splits, swap tables, and within-trial standardized 1-s inputs, each arm runs a two-stage pipeline within its $98\times S$ update set. Stage~1 trains a spatiotemporal convolutional neural network (CNN; \texttt{spatialConv(16)} $\to$ \texttt{timeConv(16, k=31)} $\to$ \texttt{AvgPool(30)} $\to$ \texttt{spatialConv2(32)} $\to$ \texttt{timeConv2(64)}, 192-d features + 64-d projection head) for 3000 AdamW steps ($lr=10^{-3}, wd=10^{-4}$, 128 pairs/step) with symmetric NT-Xent ($\tau=0.07$) over pairs of distinct training subjects viewing the same clip and 1-s window (matched encoder initialization and schedules across arms; mean pretrain top-1 retrieval 3.1\%). Stage~2 freezes the encoder, fits a training-only embedding scaler on $T\times S$, and trains an MLP classifier ($192\to 128\to 9$, LayerNorm, GELU, dropout 0.3) for 3000 steps (batch 128, validation on $1\times S$ every 300 steps; selected \RClisaSteps{}). Identical-arm null checks on split~0 gave zero weight and prediction discrepancy.

\section{Exploratory Dose Analysis}
We train MLPs $F_k$ for 6000 steps on nested sets of $k$ clips per class ($k=1,2$ on FACED and $1,2,4,6$ on SEED-VII). Each of five overlapping splits fixes the test subjects and unseen set $U^*$ across $k$ (one clip per class on FACED and two on SEED-VII). The mean of $A(F_{k_{\max}},U^*)-A(F_1,U^*)$ is \RDoseFaced{}~pp on FACED and \RDoseSeed{}~pp on SEED-VII. With both test sets fixed on FACED, lower seen accuracy drives most of the decline in $M$.

\endgroup

\end{document}